\documentclass[reprint,aps,pre,superscriptaddress,showkeys,nofootinbib,longbibliography,floatfix]{revtex4-2}

\usepackage{amsmath,amssymb}
\usepackage{mathrsfs}
\usepackage{graphicx}
\usepackage[hidelinks]{hyperref}

\begin{document}

\title{Structural elements invoking resilience of brain microvasculature to pressure fluctuations}

\author{Florian Goirand}
\thanks{F.G.\ and M.L.V.S.\ contributed equally to this work.}
\affiliation{TUM School of Natural Sciences, Department of Bioscience; Center for Protein Assemblies (CPA); Technical University of Munich, Paula-Hahn-Weinheimer-Str.~1, 85748 Garching, Germany}
\affiliation{Institut de M\'ecanique des Fluides de Toulouse, UMR 5502, CNRS, University of Toulouse, Toulouse, France}

\author{Mathieu Le Verge-Serandour}
\thanks{F.G.\ and M.L.V.S.\ contributed equally to this work.}
\affiliation{TUM School of Natural Sciences, Department of Bioscience; Center for Protein Assemblies (CPA); Technical University of Munich, Paula-Hahn-Weinheimer-Str.~1, 85748 Garching, Germany}

\author{Karen Alim}
\email{k.alim@tum.de}
\affiliation{TUM School of Natural Sciences, Department of Bioscience; Center for Protein Assemblies (CPA); Technical University of Munich, Paula-Hahn-Weinheimer-Str.~1, 85748 Garching, Germany}

\begin{abstract}
The flow of oxygen-rich blood is key to sustaining life. In particular, brain tissue is highly vulnerable to interruptions in blood flow caused by vessel-occluding strokes.
Surprisingly, although strokes in the brain surface vasculature induce large-scale blood pressure fluctuations within the surface vasculature, the directed arteriolar blood flow from the surface towards the deep cortical layers is maintained, limiting damaging intracortical blood flow alterations. We investigate here which structural properties of the tissue-pervading brain microvasculature confer resilience in arteriolar flow directionality against pressure fluctuations upstream. Numerically probing the impact of pressure fluctuations on blood flow redirection in the tissue-descending penetrating arterioles in a reconstructed mouse brain microvasculature, we find that inter-arteriole connection strength and penetrating venule location are key drivers of the resilience in flow direction. Step-by-step, abstracting the architectural elements of the brain microvasculature in simulations and subsequently analytical theories, we identify three structural elements that govern microcirculation resilience. First, the hierarchy of penetrating arterioles' large radii versus the small radii of the capillary bed centrally contributes to maintaining arteriolar blood flow orientation even in dramatic upstream pressure fluctuation scenarios. Second, the interspersed penetrating venules further shield the arterioles' connection. Third and last, the cross-connection of the surface vasculature via collateral vessels reduces the magnitude of pressure fluctuations between the connected surface arterioles. Our mechanistic insight into the role of the brain vasculature's architectural elements in maintaining resilience to strokes now provides a physics-based framework in support of clinical pictures and may provide insight for their treatment.
\end{abstract}


\maketitle

Flow networks are such a fundamental building block of life that alone the human body comprises not only an all-encompassing blood vasculature \cite{Blinder.2013,Karschau.2020,Smith.2019}, but also pancreatic ducts \cite{Dahl-Jensen.2018}, the kidney's nephron, and a lymph network. Network structure is key to network function. Structural elements such as trees enable efficient transport \cite{Murray.1926f05,Bohn.2007} and loops ensure persistent flows when individual vessels are blocked \cite{Corson.2008,Katifori.2010i6m,Karschau.2020}. Yet, the complexity of the brain vasculature by far exceeds such simple structural elements, falling short to explain the robustness in flow maintenance despite dramatic pressure perturbations.

\begin{figure*}[tbp]
	\centering
	\includegraphics[width=1.\linewidth]{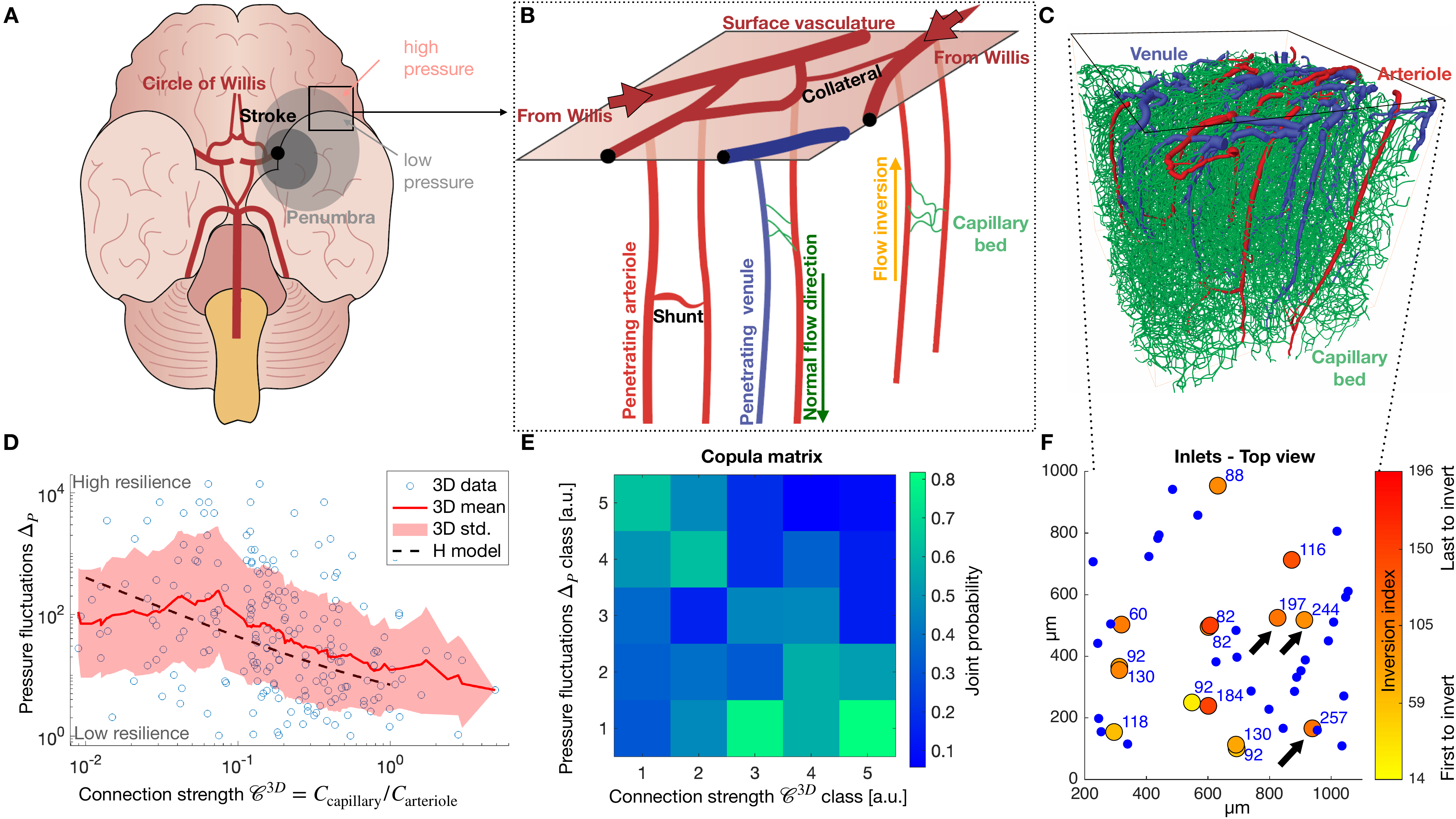}
	\caption{{\bf Reconstructed microvasculature resilient to pressure fluctuations.} (A) Occlusion of a big brain surface artery results in a flow-blocked infarcted area (black) surrounded by the so-called penumbra region (gray) of reduced blood flow. Blood delivery to the non-infarcted area is ensured by the loopy structures of the circle of Willis and surface arterioles, rerouting flow toward the penumbra region, yet reducing and inverting flows in the surface vasculature and thus generating pressure fluctuations. (B) Pressure fluctuations in the surface vasculature may impact downward flow direction in the penetrating arterioles serviced by surface vasculature. Network architecture elements that may prevent or accelerate harmful flow inversion in penetrating arterioles are their inter-connections by a capillary bed, thicker capillary vessels forming shunts, or penetrating venules nearby. Surface arterioles may be interconnected by so-called collateral vessels.
 (C) Reconstructed mouse microvasculature \cite{Blinder.2013} with arterioles (red), venules (blue), and capillaries (green) from \cite{Blinder.2013} (Permission to reprint from \cite{Goirand.2021}). (D) Pressure fluctuations required for flow inversion in penetrating arterioles decay with an increase in connection strength, measured by the ratio of conductance along the shortest conductance-weighted path between arteriole inlets through the capillary bed versus the conductance along the arteriole. Theoretical prediction derived from H  model agrees with data trend (dashed line, $x=1/2, \; a=1$). (E) The copula matrix for data in (D) confirms the anti-correlation of pressure fluctuations required for inversion with connection strength. (F) Surface view of venule outlets (blue) and arteriole inlets (warm colors) reveals that arterioles that are hard to invert, i.e.,~with high inversion index (red), are interconnected to neighboring arterioles through venules (high venule score, blue number), see black arrows. }
	\label{fig:1}
\end{figure*}

The brain vasculature is an example of complexity in structure \cite{Schmid.201995d,Kirst.2020,Todorov.2020,Xiong.2017,Ji.2026}, matching the importance of its task: the distribution of resources and the removal of waste from the brain \cite{Gould.2015,Schmid.2017,Ji.2021,Meigel.2019,Qi.2021,Kramer.2023, Gagnon.2016}. The cerebral blood flow is supplied through a collection of parallel large arteries originating from the Circle of Willis at the base of the brain. Large arteries route blood flow from the Circle of Willis to the brain surface,  where theses vessels ramify and eventually reconnect to each others via collateral anastomoses, forming a redundant loopy network of pial arterioles (Fig.~\ref{fig:1} A, B) \cite{Shih.2015,Duvernoy.1981,Epp.2023,Binder.2024}. Surface arterioles in turn service penetrating arterioles descending into the brain tissue, themselves connected via a dense, tissue-permeating network of tiny capillaries, which connect arterioles to venules ascending back to the brain surface \cite{Blinder.2013,Smith.2019,Duvernoy.1981,Ji.2026}. Particularly in light of the classical view of a general microvasculature architecture, in which penetrating arterioles branch out tree-like and merge via the capillary bed into again tree-structured venules \cite{Murray.1926f05,Ji.2026,Smith.2019}, the brain vasculature's structure with large, straight descending arterioles and ascending venules interconnected by a dense capillary mesh of much smaller microvessels appears puzzling.

The high resource consumption of the brain makes it critically vulnerable to interruptions or local blockage of blood flow, leading to severe, immediate and largely irreversible health problems such as dementia \cite{Shih.2013e2f} and in extreme cases death. Strokes, which result from the occlusion of individual vessels, induce severe blood flow fluctuations and reductions, leading to infarcted brain areas, i.e.~areas where no blood flow is present \cite{Hademenos.1997,Brundel.2011,Ji.2026}. While minor strokes in the capillary bed \cite{RUMBAUT.2005,Shih.2015} and penetrating arterioles or venules \cite{Nishimura.2007,Nguyen.2011ya,Nishimura.2010} may be compensated by rerouting flow via vessel radius adaptation \cite{Nguyen.2011ya,Nishimura.2010, Ji.2026, Schmid.2021, Lorthois.2011}, strokes impacting the brain surface vasculature can cause more serious damage. In particular, the occlusion of a cerebral artery leads to a blood-flow blocked infarcted area in the surface vasculature (Fig.~\ref{fig:1}A), surrounded by a penumbra region, i.e.~a region of reduced but non-zero blood flow \cite{Shih.2008,Desilles.2018,Epp.2023,Binder.2024}.  Albeit reduced, blood still reaches this penumbra region around the infarcted area thanks to the highly connected surface vasculature and to the loopy structure of the flow-distributing hub of the circle of Willis (Fig.~\ref{fig:1}A). Yet, flows in the surface vasculature of the penumbra region change dramatically, with flows reversing and or even stalling \cite{Shih.2008, Schaffer.2006, Glueck.2024}, consequently causing significant pressure fluctuations in their microvasculature downstream. However, despite the drastic rerouting of flows within the surface vasculature, the direction of blood flow in the penetrating arterioles is maintained,  continuously pervading the brain tissue with resource-rich blood \cite{Shih.2008}. What causes this resilience against inversion of blood flow direction in penetrating arterioles is unclear, despite its utmost importance in restricting the impact of strokes.

Here, we investigate the role of the brain microvasculature's structural elements in maintaining directed blood flow into the tissue during inflow pressure fluctuations in penetrating arterioles caused by strokes in the brain surface vasculature. Simulating pressure fluctuation in reconstructed mouse brain micro-vasculature, we observe resilience to flow inversion in penetrating arterioles. With a combination of theoretical models and simulations, we show that the hierarchy of penetrating arterioles' large radius versus the small radii of the capillary bed is key to preventing flow inversion. Moreover, penetrating venules and collaterals cross-connecting surface arterioles further increase resilience to pressure fluctuations. Our mechanistic understanding of the impact of structural elements of the brain vasculature now provides a biophysics-based rationale for clinical observations \cite{Piedade.2019} of patient-dependent vulnerability to strokes.

\section*{Results}

\subsection*{Resilience of brain microvasculature to flow inversion depends on the connection strength between arterioles}
To assess the risk of blood flow inversion in penetrating arterioles in response to a stroke, we numerically test for the onset of flow inversion in a reconstructed three-dimensional microvascular network of a millimeter-sized mouse brain sample \cite{Blinder.2013} (Fig.~\ref{fig:1}C). The data provides vessel diameters and connectivity throughout the mm-cubed volume of a C57/BL6 male mice obtained through  labeling of vessels with a fluorescent gel that maintains vessel size, subsequent imaging and segmentation to provide a faithful representation of microvasculature topology and geometry \cite{Blinder.2013}. The data set comprises $N_{\rm A}=15$ penetrating arterioles interspaced by penetrating venules and connected by a dense capillary bed. We consider the  scenario of major stroke within the upstream surface vasculature, not represented within the reconstructed microvasculature. As a result of a stroke blood pressure fluctuates in the surface vasculature particularly in the large penumbra region adjacent to the flow-blocked infact site~\cite{Shih.2008} (Fig.~\ref{fig:1}A). We aim to consistently quantify which magnitude of pressure fluctuations at the surface vasculature would trigger a harmful flow inversion in a penetrating arteriole and thus disrupt oxygen supply to the brain. To this end, we represent the reduced blood flow due to a stroke in the upstream surface vasculature by lowering the inlet pressure in all potentially inverting arterioles $P_{\rm invert}^{i \in N{\rm a}}$ except for one reference arteriole whose inlet pressure remains at its physiological value $P_{\rm reference}>P_{\rm invert}^{i \in N{\rm a}}$ mimicking the unaffected surface vessels. We further keep blood flow outlets at the surface venules at their physiological value $P_{\rm outlet}<P_{\rm invert}^{i \in N{\rm a}}<P_{\rm reference}$ \cite{Hernandez.201962h}. By continuously lowering $P_{\rm invert}^{i \in N{\rm a}}$ we score an inversion event when blood flow inverts in any segment of the lower pressure arterioles implying that blood flows now from the bottom of the capillary bed to its surface, which we characterize by the normalized inversion pressure fluctuation $\Delta_P:= \left(P_{\rm reference}-P_{\rm outlet}\right)/\left(P_{\rm invert}-P_{\rm outlet}\right)$. We keep decreasing the pressure and rank arterioles by their onset of inversion until all the lower-pressure inlet arterioles are inverted, then we choose another reference arteriole to keep at its physiological pressure and restart lowering pressure in the remaining arterioles. We score the arteriole's inversion index as the sum over their rank across all 15 permutations, with a low index thus signifying low resilience and a high score high resilience (Fig.~\ref{fig:1}F). We further track, for each pair of arterioles, at $P_{\rm invert}$ and at $P_{\rm reference}$, the first inversion pressure across all permutations of arterioles. We observe that on average high-pressure fluctuations around 100-fold are required to provoke inversion (Fig.~\ref{fig:1}D). To put such large required pressure fluctuations into perspective, we employ graph theory \cite{Spielman.2011,Strake.2019,Goirand.2021b,Verge-Serandour.2026,Marbach.2023} to analytically derive which pressure fluctuations may arise in the surface vasculature due to a stroke-induced occlusion (SI Appendix). We estimate for physiological parameters of mouse surface vasculature \cite{Glueck.2024, Baumbach.2003, Blinder.2010, Blinder.2013} that typical stroke-induced pressure fluctuation should be below 10-fold but may reach order 100-fold when a short surface vessel servicing penetrating arterioles at both ends within a large surface vessel loop length \cite{Blinder.2010} is occluded (SI Appendix). So - on average - pressure fluctuations required to invert flow are larger than the large pressure fluctuation caused by a stroke in the surface vasculature. Which structural elements of the microvasculature ensure such resilience against pressure fluctuations?

We notice that the pressure fluctuations required for inversion depend on how well-connected a pair of arterioles is (Fig.~\ref{fig:1}D). To measure the connection strength of an inverting arteriole, we calculate the conductance of the shortest conductance-weighted path between the inlets of any pair of reference and inverted arteriole,  $C_{\rm capillary}$. We contrast the conductance between penetrating arterioles' inlets with the total conductance of the respective inverted arteriole $C_{\rm arteriole}$ by calculating their connection strength as $\mathcal{C}^{\rm 3D}:=C_{\rm capillary}/C_{\rm arteriole}$. A connection strength $\mathcal{C}^{\rm 3D}$ much smaller than one indicates better blood flow conductance along the penetrating arteriole than across the capillary bed, which is typically the case in the brain microvasculature \cite{Gould.2017} and consistently in our dataset. A $\mathcal{C}^{\rm 3D}$ close to one, on the contrary, implies that the two-arteriole inlets are well connected through the capillary bed, as their shortest path has a conductance as high as the arterioles. 
\begin{figure*}[htb]
	\centering
	\includegraphics[width=\linewidth]{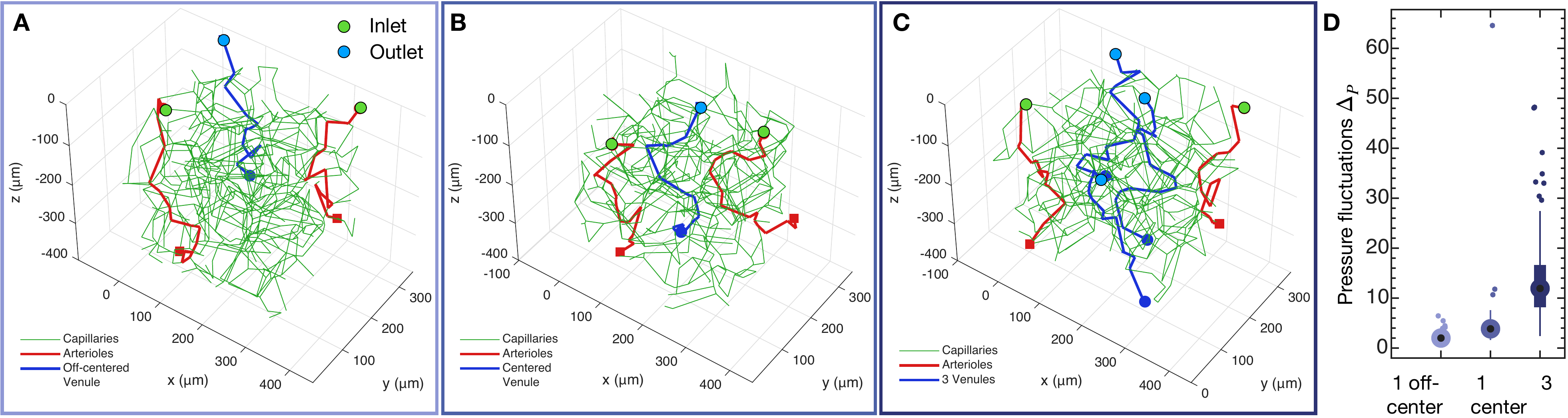}
	\caption{{\bf Venules shielding connection between arterioles increase pressure fluctuations required for inversion.} Increasing venule shielding in three-dimensional microvasculature model by positioning a single venule off-center (A) mid-center (B) or three venules spanning both off-center and mid-center positions (C) subsequently increases pressures required for inversion (D). Simulation over 100 independent runs on a cubic length of $350\mu$m, $L_c=75\mu$m, $h=1.5$. Inversion pressures fluctuations of exemplary networks:  $\Delta_P=1.71$ (A), $\Delta_P=2.89$ (B),  $\Delta_P=16.24$ (C).}
	\label{fig:2n}
\end{figure*}
Correlating an arteriole's pressure fluctuation required for inversion, $\Delta_P$, with the connection strength, $\mathcal{C}^{\rm 3D}$ (Fig.~\ref{fig:1}D), we find that a higher connection strength, i.e.,~a good connection through the capillary bed, correlates with a lower pressure fluctuation required for inversion. A stronger connection through the capillary bed makes flow direction less resilient to inversion, while being less connected requires higher pressure fluctuations for inversion. Since the anti-correlation of  pressure fluctuations to connection strength (Fig.~\ref{fig:1}D) is affected by finite sample size and the, thus, associated boundary artifacts, intrinsic noise, and heterogeneity, we statistically test the correlation with a copula matrix. The copula matrix substantiates the anti-correlation between $\Delta_P$ and $\mathcal{C}^{\rm 3D}$ marked by its bright diagonal (Fig.~\ref{fig:1}E). Yet, we observe that poor arteriole connection strength might not be the only structural element rendering flow inversion unlikely: We observe that specifically arterioles surrounded by venules (see arrows in Fig.~\ref{fig:1}F) are marked by a high inversion score of 122, 121, 149 $\in$ [14,196] and thus require much higher pressure fluctuations for inversion than other similarly connected arterioles. Quantifying how many venule vessel segments are part of the shortest path between the considered arteriole inlet and all other arterioles inlets signifies large numbers of 257, 197, 244 for the above listed arterioles surrounded by venules. Thus, venules appear to effectively shield arterioles from inversion due to pressure fluctuations. Yet, the limitations in size, statistics, and boundary artifacts of the reconstructed micro-vasculature prevent stringent mechanistic insight into how structural elements of the microvasculature impede flow inversion. We, therefore, turn to an abstracted model vasculature to focus on the role of the two key structural elements we identified so far: a) venule location and b) connection strength between arterioles via the capillary bed.

\subsection*{Venules shielding arterioles supports resilience}
To gain mechanistic insight into the impact of structural elements, we investigate pressure fluctuation-driven flow inversion in a three-dimensional microvasculature model composed of capillary mesh, following \cite{Smith.2019}, which embeds a pair of penetrating arterioles and a designated number of penetrating venules (Fig.~\ref{fig:2n} A,B,C) (see Materials and Methods). The arterioles and venules are characterized by a larger radius $r_{\rm arteriole}$ than the capillaries $r_{\rm capillary}$, quantified by hierarchy factor, $h=r_{\rm arteriole} /r_{\rm capillary}$. As before, we quantify the onset of inversion for any microvasculature structure by keeping one arteriole at fixed pressure $P_{\rm reference}=1$ while the other arteriole's inlet pressure is lowered to identify the pressure fluctuations required to invert flows in the arteriole of lower inlet pressure $0<P_{\rm invert}<1$, while venule outlet pressure is kept at zero pressure. Again as before, the minimal pressure fluctuations required for inversion are quantified by  $\Delta_P=P_{\rm reference}/P_{\rm invert}$, accounting for zero outlet pressure here. We first turn to quantify $\Delta_P$ while altering the location of venules (Fig.~\ref{fig:2n} A,B,C).

We probe the pressure fluctuations required for inversion for a single venule off-centered from the direct euclidean distance of both arterioles  (Fig.~\ref{fig:2n} A),  a single venule centered between both arterioles  (Fig.~\ref{fig:2n} B) and three venules centered and off-centered between both arterioles (Fig.~\ref{fig:2n} C). We find that the required pressure fluctuations increase the more venules shield the connection between both arterioles through the capillary bed  (Fig.~\ref{fig:2n} D). Mechanistically shielding venules drain the blood flow from individual arterioles, such that even small pressures at arteriole inlets are sufficient to maintain directed flow into the tissue.
We, therefore, substantiate within our three dimensional microvasculature model our hypothesis from the reconstructed microvasculature data set that venules shield arterioles and thus protect them from inversion.

\begin{figure*}[tbp]
	\centering
	\includegraphics[width=\linewidth]{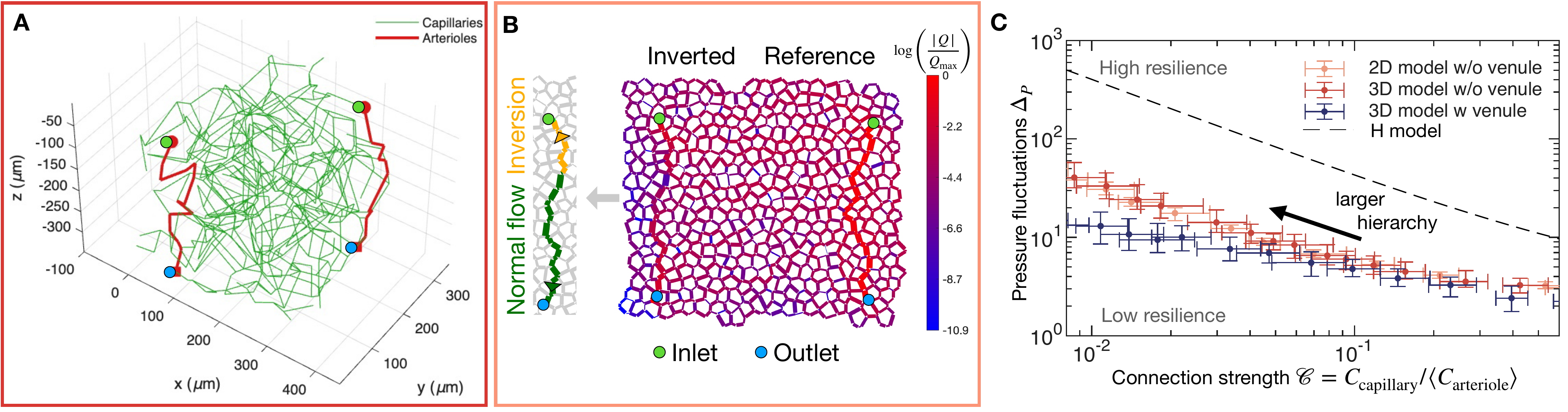}
	\caption{{\bf Three-dimensional and two-dimensional microvasculature model reveal consistently connection strength as resilience governing structural element.} (A) Exemplary arteriole-only three-dimensional microvasculature model underlying data in (C) (cubic length $350\mu$m, $L_c=75\mu$m, h=1.5). (B) Exemplary inversion of flow $Q$, normalized by its maximum value, in the two-dimensional microvasculature model for an arteriole pair ($h=1.5$, first inversion at $\Delta_P=4.4$, shown $\Delta_P=44$). Inset represents the part of the arteriole that undergoes inversion.  (C) Minimal pressure fluctuations $\Delta_P$ required for inversion as a function of the connection strength $\mathcal{C}$ consistently follows H model prediction in simulations of three-dimensional (dark red) and two-dimensional microvasculature model (light red) (data points: median with 25/75 percentile, average over 100 independent runs, with $h\in[0.7,2.0]$). Addition of three shielding venules in three-dimensional model (dark blue, see Fig.~\ref{fig:2n}C) recapitulates, in addition to H model for mid level connection strength, lower resilience at low connections strength observed in reconstructed microvasculature. H model for $x=0.5,\; a=1$ (black dashed line).}
	\label{fig:2}
\end{figure*}

\subsection*{Arteriole connection strength governs resilience}
We next turn to address the role of the connection strength by systematically altering the hierarchy between arterioles and capillaries $h$ for the case with three shielding venules (Fig.~\ref{fig:2n} C). To account for the two arteriole scenario of our model, we adapt the connection strength $\mathcal{C}=C_{\rm capillary}/\langle C_{\rm arteriole}\rangle$ to the average conductance of both arterioles.  We observe that the pressure fluctuations required for inversion, $\Delta_P$, decay with connection strength between both arterioles $\mathcal{C}$ (Fig.~\ref{fig:2} C, blue). The three-dimensional model thus captures well the resilience we observed in the reconstructed microvasculature earlier (Fig.~\ref{fig:1} D). However, knowing already that venules strongly impact the magnitude of pressure fluctuations required for inversion, we seek to disentangle the role of venules and connection strength regarding resilience. We therefore reduce our three-dimensional microvasculature model by removing all venules altogether, instead denoting the arteriole end nodes as outlets at zero pressure (Fig.~\ref{fig:2} A). Again numerically quantifying pressure fluctuations required for inversion we recover the decay with connection strength.  The presence of venules only modifies the qualitative behavior at very low connection strength (Fig.~\ref{fig:2} C) in line with the reconstructed microvasculature (Fig.~\ref{fig:1} D). In fact, the decay with connection strength persists if we reduce the microvasculature even further to a two-dimensional microvasculature, abstractly representing a cross-section through a capillary bed with two arterioles (Fig.~\ref{fig:2} B,C). In both models pressure fluctuations decay in a power law with $\mathcal{C}$ (see SI Appendix for simulations stretching larger orders of connection strength than physiological). Notably, while our three-dimensional microvasculature model faithfully represents mouse capillary statistics in topology, vessel length, transit time and flow at a constant vessel radius \cite{Smith.2019}, variability in capillary bed conductance in the two-dimensional microvasculature model arises from a uniform distribution of vessel radii up to an upper bound at only slight variations in vessel length. Thus, the agreement between three- and two-dimensional model underlines that the exact statistics of conductance and topology in the capillary bed are negligible compared to the connection strength in predicting robustness to inversion.

And yet the connection strength $\mathcal{C}$ quantifies multiple structural microvasculature elements at the same time. First, it measures the hierarchy in arteriole radius versus capillary bed radius (hierarchy), i.e.~for equal arteriole length and capillary bed path $\mathcal{C} \simeq 1/h^4$ (see SI Appendix) (Fig.~\ref{fig:2}C). Second, the connectivity strength measures the relative length of an arteriole versus the distance between a pair of arterioles through the capillary bed. Last, the connection strength picks up variations in conductance along the conductance-weighted path through the capillary bed, which might deviate from the general hierarchy between capillary bed and arteriole radii. For example, by adding a shunt \cite{Duvernoy.1981}, a bigger than average radius connection between arterioles through the capillary bed, while keeping the overall hierarchy fixed,  $\mathcal{C}$ grows with the shunt's capacity. And yet all three structural elements are captured by the connection strength, with pressure fluctuations required for inversion, $\Delta_P$, decaying with a power law of the connection strength $\mathcal{C}$. Mechanistically the power-law behavior translates to an increase in resilience against inversion for smaller connection strength either arising from a higher radius hierarchy between arteriole to capillary bed or a weaker arteriole connection strength via the capillary bed arising from a larger distance between arteriole pairs or the individual conductances within a capillary bed.

Taken together, the microvasculature models confirm arteriole connection strength as key structural element that determines the pressure fluctuations required for flow inversion. Strikingly, the connection strength, although comprising multiple aspects of vascular architecture, captures network resilience. To understand the simple power-law dependence, we next aim at an, albeit even more abstracted, but fully analytical tractable description of the microvasculature's structural elements to gain mechanistic insight.

\begin{figure*}[tbp]
	\centering
	\includegraphics[width=\linewidth]{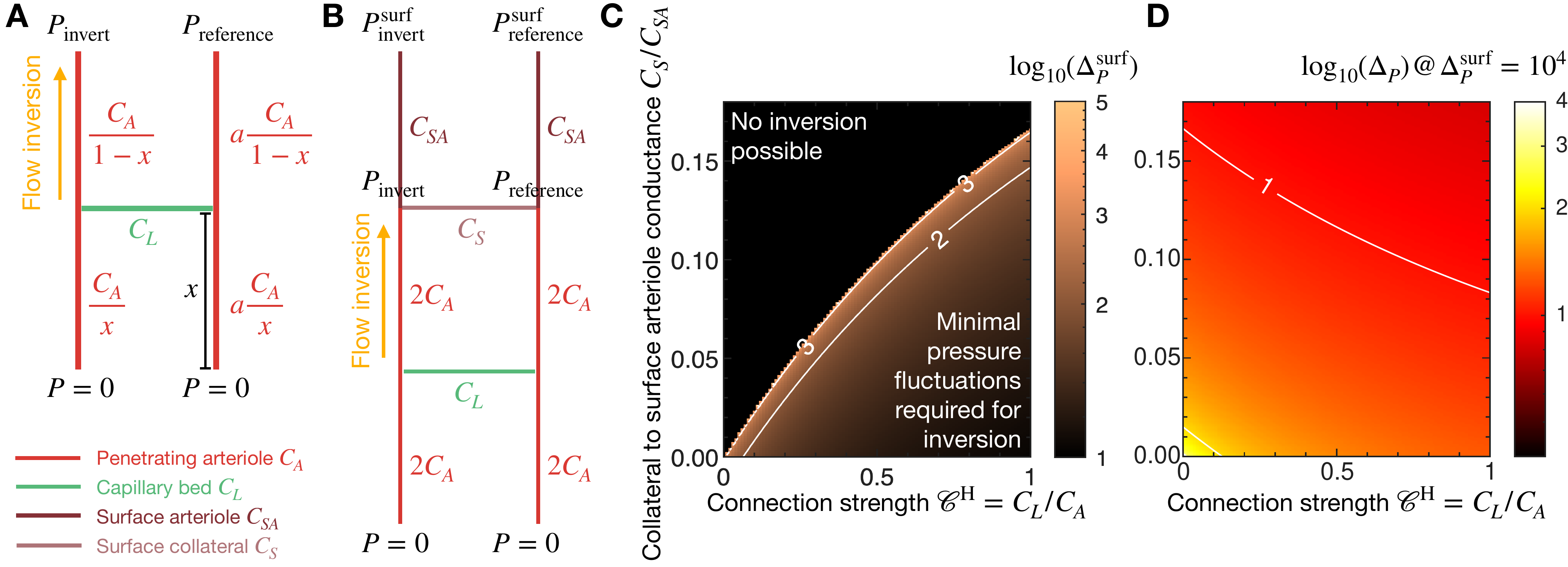}
	\caption{{\bf Abstraction of microvasculature into H model reveals how hierarchy, embedded in connection strength, and collaterals
increase arteriole resilience to inversion.} (A) Schematic of the H model and (B) the H model expanded by a cross-connecting surface arteriole, i.e.,collateral, and nomenclature. (C) Minimal pressure fluctuations at surface arterioles required for inversion increase with collateral conductance relative to the conductance of arterioles they are cross-connecting until inversion becomes simply impossible at all. (D) Collaterals dampen the pressure fluctuations propagating to the inlets of penetrating arterioles, here up to 1000-fold for the case of $\Delta_P^{\rm surf}=10^4$. Taken together, low capillary bed connection strength $\mathcal{C}^{\rm H}$, achieved by large hierarchy in arteriole conductance $C_A$ to capillary
bed conductance $C_L$, in addition to surface collaterals render vasculature resilient to inversion.  $C_{SA}=2C_A,\; x=0.5$.}
	\label{fig:3}
\end{figure*}

\subsection*{Analytical theory predicts correctly the impact of arteriole connection strength}
Aiming to uncover mechanistically the impact of arteriole hierarchy, i.e.~the difference in radii of arterioles versus capillaries, and arteriole pair distance via the capillary, comprised within the connection strength, we reduce the microvasculature's essential elements to an H-shaped network composed of two adjacent vertically penetrating arterioles of conductance $C_A$ and $a\,C_A$ connected via a horizontal lateral vessel representing the capillary bed of conductance $C_L$ (Fig.~\ref{fig:3}A). Although the capillary bed is connecting arterioles laterally along their whole length, we here condense the capillary bed to a single lateral vessel, which we assign a relative position $x$ from the arteriole outlets. The position $x$ is relevant only if a shunt vessel dominates the capillary bed. The analogue connection strength $\mathcal{C}^{\rm H}=C_L/C_A$ clearly captures hierarchy and arteriole pair distance.  The simple H model now allows us to analytically derive the pressure fluctuations $\Delta_P^{\rm H}=P_{\rm reference}/P_{\rm invert}$ required for inversion when lowering the inlet pressure in one arteriole $0<P_{\rm invert}<1$ while keeping the inlet pressure of the other one fixed $P_{\rm reference}=1$ and setting $P=0$ at the outlets at the bottom of the penetrating arterioles (SI Appendix)
\begin{equation}
	\Delta_P^{\rm H}> \frac{1}{x^2 \mathcal{C}^{\rm H}}+\frac{1}{x}+\frac{1}{a}\left( \frac{1}{x}-1\right).
    \label{eqn_invcondH}
\end{equation}
In agreement with our previous simulations of the three- and two-dimensional microvasculature model, the analytical results uncover the connection strength $\mathcal{C}^{\rm H}$ as the key factor preventing inversion, unless a shunt vessel at a specific tissue depth $x$ dominates the capillary bed. An asymmetry in arteriole conductance, $a$, also leaves the general dependence on $\mathcal{C}^{\rm H}$ unchanged. In particular, we retrieve the power law dependence of $\Delta_P^{\rm H}\propto(\mathcal{C}^{\rm H})^{-1}$ (dashed line in Fig.~\ref{fig:2} C) which dominates for small connections strength where we obtain exponents of $-0.9966$ and $-0.9855$ in the three-dimensional and two-dimensional microvasculature model, respectively (SI Appendix). This close agreement between the simple H model and the three- and two-dimensional microvasculature model is surprising and underlines that the details of the capillary bed can be subsumed in the connection strength for resilience to inversion.  Given the success of the H model in predicting the impact of structural elements of the microvasculature on inversion, it seems prudent to include further structural elements not covered so far by us but implicated to determine the impact of strokes \cite{Piedade.2019}: cross-connections among the surface vasculature arterioles or collaterals.

\subsection*{Surface collaterals make inversion almost impossible}
To address how cross-connections of surface arterioles, so-called collaterals, may lower the impact of strokes \cite{Schaffer.2006,Piedade.2019}, we extend the H model by adding upstream surface arterioles of conductance $C_{SA}$ serving the inlets of the already accounted for penetrating arterioles (Fig.~\ref{fig:3}B). We connect surface arterioles at their outlets, thus connecting also the inlets of the penetrating arterioles, by a so-called collateral vessel of conductance $C_S<C_{SA}$. The extension to account for cross-connecting surface vasculature arterioles now elucidates how high-pressure fluctuations may be mitigated: say, one penetrating arteriole is connected to a surface arteriole suffering from low pressure in the penumbra region, $P_{\rm invert}^{\rm surf}$, while another penetrating arteriole is served by a surface arteriole originating from outside the stroke-affected region and, thus, remains at physiological pressure, $P_{\rm reference}^{\rm surf}$. Yet, how strongly such pressure fluctuations at the level of the surface arterioles, $\Delta_P^{\rm surf }:=P_{\rm reference}^{\rm surf}/P_{\rm invert}^{\rm surf}$, are propagated down to the inlets of the penetrating arterioles, $\Delta_P^{\rm H}$, and, thus, impact flow inversion depends on the presence of cross-connecting surface vasculature arterioles. Equating their interdependence results in a non-linear relationship (SI Appendix). Considering the extreme case of diverging pressure fluctuations at the surface arterioles' inlets $\Delta_P^{\rm surf}\to \infty$ reveals that surface collaterals limit the pressure fluctuations propagated to the inlets of penetrating arterioles proportional to their conductance relative to the surface arterioles' conductance, $C_{S}/C_{SA}$ (SI Appendix)
\begin{equation}
\lim_{\Delta_P^{\rm surf}\to \infty}\Delta_P^{\rm H}=\frac{2 (\mathcal{C}^{\rm H}+2)\left(\frac{{C}_S}{C_{SA}}+\frac{C_A}{C_{SA}}+1\right)+\mathcal{C}^{\rm H}}{2 (\mathcal{C}^{\rm H}+2) \frac{{C}_S}{C_{SA}}+\mathcal{C}^{\rm H}\frac{C_A}{C_{SA}}}.
\end{equation}
For example pressure fluctuation of $\Delta_P^{\rm surf} = 10^4$ at the level of surface arterioles may get diminished up to 1000-fold by the presence of collateral vessel cross-connecting penetrating arteriole inlets (see Fig.~\ref{fig:3} D). And yet the non-linear relationship between surface and penetrating arteriole inlet pressures asks to map out how both collaterals and connection strength impact pressure fluctuations necessary for flow inversion.

Analytically deriving when surface pressure fluctuations $P_{\rm invert}^{\rm surf}<P_{\rm reference}^{\rm surf}$ trigger flow inversion in the penetrating arterioles we find inversion impossible for $ \mathcal{C}^{\rm H}/(\mathcal{C}^{\rm H}+2) <2C_S/C_{SA}$ independent of the pressure fluctuations (top left black area in Fig.~\ref{fig:3}C) (SI Appendix). Outside this regime, i.e.~for  $ \mathcal{C}^{\rm H} /(\mathcal{C}^{\rm H}+2) >2C_S/C_{SA}$ inversion appears for pressure fluctuation obeying (colored area in Fig.~\ref{fig:3}C),
\begin{eqnarray}
\Delta_P^{\rm surf} >\frac{\mathcal{C}^{\rm H} +2\mathcal{C}^{\rm H}\frac{C_A}{{C}_{SA}}+2(\mathcal{C}^{\rm H}  +2 ) \left(1+\frac{{C}_{S}}{{C}_{SA}}+\frac{C_A}{{C}_{SA}}\right)}{\mathcal{C}^{\rm H}-2\frac{{C}_{S}}{C_{SA}}( \mathcal{C}^{\rm H}   +2)},
\end{eqnarray}
which is consistent with the required pressure fluctuations at the inlets of the penetrating arterioles \eqref{eqn_invcondH} when converting surface pressure fluctuations to pressure fluctuations at inlets of penetrating arterioles.

\begin{figure*}[tbp]
\centering
\includegraphics[width=.9\linewidth]{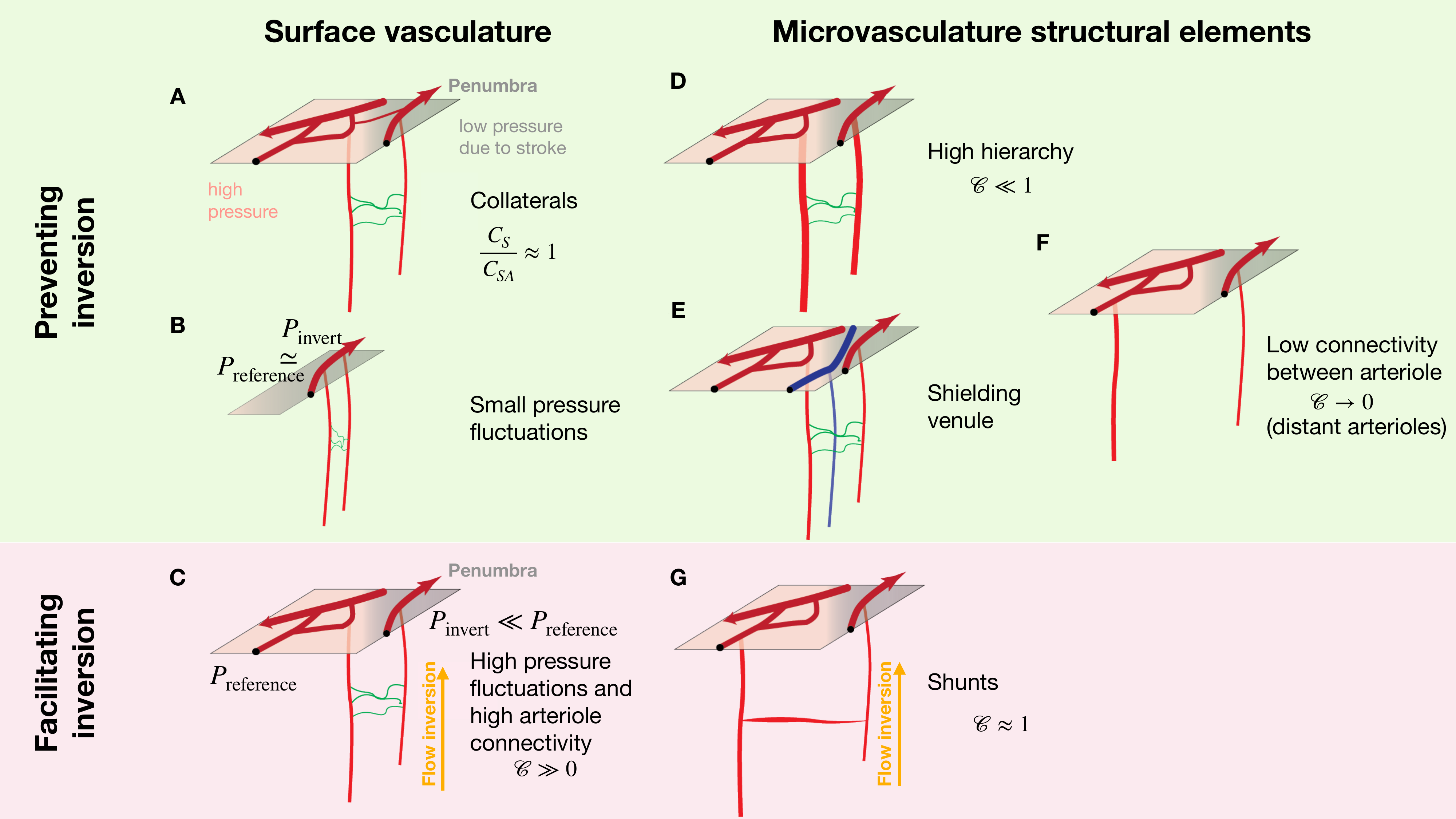}
\caption{{\bf Summary of surface vasculature and microvasculature structural elements providing resilience to inversion} (A) Collaterals cross-connecting surface vasculature as well as (B) disposition of penetrating arteriole inlets prevents inversions if arterioles are sourced by the same point upstream in the circle of Willis and thus experience small pressure fluctuations. (C) Only arterioles that are close, well-connected through the capillary bed, and sourced by different points of the circle of Willis, i.e., penumbra and unaffected region, will experience high pressure fluctuations, facilitating inversion. Even at high pressure fluctuations, inversion can be prevented by microvasculature structural elements such as (D) high hierarchy between penetrating arterioles and capillary bed, (E) venules interlaced between penetrating arterioles shielding their connection, or (F) penetrating arterioles being so distant to each other such that there is very low connectivity between them through the capillary bed.
(G) However, shunts short-circuiting penetrating arterioles likely induce inversion even in far-away arterioles. Capillary bed in green, venules in blue, and surface vasculature, penetrating arterioles, and shunts in red. }
\label{fig:4}
\end{figure*}

Mapping out the minimal surface pressure fluctuations underlines the impact of surface collaterals (Fig.~\ref{fig:3}C). While we recover a $(\mathcal{C}^{\rm H})^{-1}$ scaling at zero collateral conductance $C_S=0$, inversion requires higher and higher pressure fluctuation or is even plain impossible with growing collateral conductance versus surface arteriole conductance $C_S/C_{SA}$. If of significant conductance, the surface collateral passively reroutes flows among the penetrating arteriole inlets, making high-pressure differences between them hard or impossible.
We thus deduce that surface collaterals are key in microcirculation resilience to dramatic pressure fluctuations, in line with clinical observations highlighting the vulnerability of patients lacking collaterals \cite{Piedade.2019}.

\section*{Discussion}
We investigate which structural elements of the brain microvasculature enable resilience to inversion of blood flow into the brain tissue in the event of upstream pressure fluctuations. We identify two different levels at which resilience is established (Fig.~\ref{fig:4}): mitigation of pressure fluctuations at the surface vasculature directly, and structural resilience of the microvasculature to maintain flow direction. Our analytical calculations show that collaterals, cross-connecting surface arterioles, increase pressure fluctuations required for inversions even up to a regime where inversion is physically impossible (Fig.~\ref{fig:4}A). Mechanistically the same effect is achieved if two penetrating arterioles are sourced from the same surface arteriole (Fig.~\ref{fig:4}B). At the microvascular level, enhanced resilience to flow inversion arises from several structural elements: a pronounced hierarchy in vessel radii between arterioles and the connecting microvessels in the capillary bed (Fig.~\ref{fig:4}D), large distances between adjacent arterioles (Fig.~\ref{fig:4}F), and the interposition of venules, which further shield arterioles from large pressure fluctuations (Fig.~\ref{fig:4}E). Together, these structural elements promote passive mechanisms that functionally decouple arterioles, thereby increasing the overall resilience of microcirculation under perturbed conditions.

The role of surface collaterals in preventing severe damage upon strokes has been uncovered in mice strains varying in the number of collaterals \cite{Beard.2014, Zhang.2010om4,Chalothorn.2007,Schaffer.2006} and patient outcome \cite{Piedade.2019}. In fact, surface collaterals dilate in the event of a stroke and thereby increase their conductance \cite{Epp.2023,Binder.2024}. While our work does not touch details of the surface vasculature during stroke such as rerouting of flow \cite{Schaffer.2006} or vessel dilation \cite{Lorthois.2011}, we capture the impact onto the microvasculature downstream. Within our analytical model we now understand why high conductance collaterals are essential in providing resilience in blood flow in the event of pressure fluctuations caused by strokes. In the same vein, the observed vulnerability of patients with large capillaries connecting penetrating arterioles \cite{Piedade.2019} in a so-called shunt is here reconciled with the lack of resilience of the microvasculature at high arteriole connection strength.

The theoretical quest to connect flow network architecture to network function dates back more than a century to the proposition of Murray that vasculature should form a tree to minimize dissipation \cite{Murray.1926f05}. Indeed trees minimize dissipation \cite{Bohn.2007}, but loops induce robustness to occlusions \cite{Corson.2008, Katifori.2010i6m, Karschau.2020}. In disordered flow networks the role of connectivity \cite{Rocks.2021} and the shielding of connectivity by venules \cite{Gavrilchenko.2019} in propagating pressure changes has been implicated.  And yet the brain microvasculature only combines these structural elements into a simple network motif, an H, that captures the brain microvasculatures' crucial function, the persistent perfusion of the brain. Our work briefly touches the importance of collaterals within the surface vasculature but hopefully stimulates further studies on robustness potentially induced by further structural elements of the surface vasculature or its active regulation with the advent of advances in microscopy \cite{Ji.2026,Epp.2023,Binder.2024}.

Flow patterns and flow direction in an interwebbed vessel network like the brain microvasculature cannot, in general, be read of from local vessel geometry. Because fluid volume is conserved at every network node the pressure field follows from $\mathscr{L} \vec{P}=\vec{I}$, where the graph Laplacian $\mathscr{L}$, constructed from vessel conductances, bears all network geometry and topology information and $\vec{I}$ the nodal in-and outflows. While the system is per se linear and readily solved numerically for even much larger networks than considered here, its solution is inherently non-local: through the (pseudo-) inverse of the graph Laplacian, the pressure at each network node depends on all in- and outflows and the entire network geometry and topology. As a consequence, flow in an individual vessel can reverse in response to perturbations, like pressure fluctuations, elsewhere in the network. Yet, to identify which structural elements of the network prevent the propagation of perturbations is hidden in the non-local (pseudo-) inverse graph Laplacian. Reduced models, like the H model of our study, here help to attribute resilience to structural elements and as a minimal motif allow to read off the re-direction of flow from the H model vessel geometry.

Although the brain vasculature appears among the most crucial for the functioning of our body, it is likely also the one that we know about most. It is therefore very likely that the structural elements found here to increase resilience are equally employed in other vasculature systems and may help when printing vascularized tissue and organs and forging therapeutic treatment.

\section*{Materials and Methods}

\subsection*{Three-dimensional microvasculature models}
To systematically investigate the impact of microvascular structural elements, we simulate a three-dimensional microvasculature by first creating a capillary bed that follows mouse microvascular statistics for vessel length distribution, topological measures, transit time, and flow, employing the Voronoi space tesselation of \cite{Smith.2019}. Following \cite{Smith.2019}, capillary vessel radii are set to $r_{ij}=5\mu$m but differ in conductance due to their variation in length. We then set start and end nodes of two arterioles and a desired number of venules by selecting among the capillary nodes nodes around a chosen $x,y,z$ location within one Voronoi cell size in $x,y$ and three Voronoi cell sizes in $z$. Arteriole and venule are then designated by selecting the capillary vessels forming the shortest conductance-weighted path between the selected start and end nodes and multiplying the radii with the designated hierarchy factor $h$.

\subsection*{Two-dimensional microvasculature models}
To probe the structural elements of microvasculature reduced to two dimensions, we start with a capillary mesh consisting of $N_{\rm hex}=20\times 20$ randomized hexagons, which are generated by randomizing the position of Voronoi cell centers corresponding to a hexagonal tiling of space by displacing  each cell center by a vector from a uniform distribution in angle $[0, 2\pi]$ and uniform distribution in radius $[0,0.6R]$, with $R$ the circumradius of the regular hexagonal lattice. The Voronoi tesselation is performed with voro++ \cite{Rycroft.2006}. The resulting vessels are thus random in length and get assigned a radius uniformly drawn from $\in(0,1)$. Note, in contrast to the three-dimensional microvasculature model where the vessel radius is fixed, here vessels vary in conductance mainly due to the variation in radius. Within the capillary mesh, two arterioles are embedded by drawing four mesh nodes two to three hexagons distant from each mesh boundary. Designating the upper nodes as arteriole inlets and lower nodes as arteriole outlets, the vessels constituting the shortest conductance weighted path to the respective outlets are increased in vessel radius by hierarchy factor $h$ and designated as arteriole.

\subsection*{Connection strength}
We define the connection strength, $\mathcal{C}:=C_{\rm capillary}/C_{\rm arteriole}$, as the ratio of the conductance along the shortest conductance-weighted path between each arteriole inlet through the capillary bed $C_{\rm capillary}$ and the mean conductance of both arterioles  $C_{\rm arteriole}$.  As conductance scales with the fourth power of radius, the forth power of the hierarchy factor in the three-and two-dimensional model, $h^4$, is a good approximation of the hierarchy between arterioles and capillary bed and thus compares to the connection strength $\mathcal{C}$ (SI Appendix). To calculate $C_{\rm arteriole}$  we treat each penetrating arteriole as a tapered tube and thus sum the conductance of each arteriole segment between inlet and outlet connecting nodes $i$ and $i+1$, i.e., $C_{i,i+1} = \pi r_i^4/(8\eta l_i) \cdot 3dr^3/(1 + dr + dr^2)$, with $dr=r_{i+1}/r_i$ such that  $C_{\rm arteriole,1}=1/(\sum_i1/C_{i,i+1})$ and $C_{\rm arteriole}$ the average conductance of both penetrating arterioles.

\subsection*{Flow calculation from given network architecture}
To calculate the flow resulting from the boundary pressures, we neglect the non-Newtonian properties of the blood and characterize the fluid by a constant viscosity of ($\eta=3.5\times 10^{-3}$~Pa.s). Note, that by assuming a constant blood viscosity as in prior work on microvasculature \cite{Smith.2019} we likely underestimate the viscosity of blood in the capillary bed and thus overestimate its conductance. Therefore the effect of blood shear thinning \cite{Pries.1996,Schmid.201995d} leading to higher viscosity at low shear might further enhance microvasculature robustness. The microvasculature is considered as a network of tubes where Poiseuille's law applies for each vessel segment and conservation of fluid volume known as Kirchhoff's law applies at all network nodes. The network architecture excluding inlets and outlets is encoded in a conductance matrix $C$, where each $C_{ij} = \pi r_{ij}^4/(8\eta l_{ij})$ if the nodes $i$ and $j$ are connected and $0$ otherwise, with $l_{ij}$ the length and $r_{ij}$ the radius of each vessel segment $ij$, respectively. The conductance matrix defines the weighted graph Laplacian $\mathscr{L}_{ij}=-C_{ij}+\left(\sum_k C_{ik}\right)\delta_{ij}$, with $\delta_{ij}$ the Kronecker delta. Boundary pressures $P_j$ at inlet/outlet $j$ give rise to an inflow/outflow $I_i$ at a node $i$ of $I_i=C_{ij}P_j$ if node $i$ is connected to node $j$ or zero otherwise \cite{Goirand.2021}. Boundary pressures and zero outflow at internal nodes together with the network architecture, determine the pressure at each network node by $P_i=\mathscr{L}_{ij}^{-1}I_{j}$, see SI Appendix. Flow rates $Q_{ij}$ along vessel segments follow from $Q_{ij}=C_{ij}(P_i-P_j)$. In the case of arterioles-only arteriole end nodes are designated as outlets with zero pressure, whereas in the case with venules, venule end nodes at the, same height in $z$ as arteriole inlets, are designated as outlets with zero pressures, while arteriole end nodes and venule start nodes conserve fluid volume as in any other network nodes as well. We rescale the pressure drop between inlets and outlets to $50$mmHg \cite{Blinder.2013} by normalizing pressures with $P_0=50$mmHg. For the three-dimensional and two-dimensional microvasculature model vessel length is rescaled by $L_c=75\mu\rm{m}$ to represent mice \cite{Smith.2019}, vessel radius is rescaled by the mean capillary bed radius $r_c=5\mu\rm{m}$ \cite{Smith.2019}. All observables investigating the resilience to pressure fluctuations are, however, non-dimensional by construction.

\subsection*{Pressure fluctuations driving inversion}
In the two- and three-dimensional microvasculature model we test for inversion by setting the pressure at the inlet of the reference arteriole to $P_{\rm reference}=1$ and first coarsely determining the order of magnitude of the inversion pressure $P_{\rm reference}\in [10^{-n},10^{1-n}]$ by decreasing pressure $P_{\rm reference}$ at the inlet of the parallel arteriole starting from $n=1$. Subsequently we search for the inversion pressure by a bisection algorithm within the identified interval until a precision of one hundredth of the initial interval is reached or 50 iterations were exceeded and mark the accuracy of the determined inversion pressure as the half-width of the final interval. The pressure variation is quantified by the pressure ratio at the inlets $\Delta_P^{\rm 2D}:=P_{\rm reference}/P_{\rm invert}$. We score inversion when the flow in the inverting arteriole reverses toward the inlet.

\subsection*{Data, materials, and software availability}
Software and Mathematica code are available at mediaTUM (\url{https://doi.org/10.14459/2026mp1858143}).

\subsection*{Use of AI-assisted technologies}
During the preparation of this work, Claude (Anthropic; Sonnet 4.6) was used to generate the first draft of the code for the three-dimensional microvasculature model based on reference \cite{Smith.2019}, to annotate all simulation code and check for inconsistencies. All AI-assisted code was reviewed, tested, and validated by the authors before use. Grammarly (Grammarly Inc.) was used to check grammar and language in the manuscript text; the authors reviewed and take full responsibility for the final text.

\section*{Author contributions}
K.A.~designed research. F.G.~and K.A.~performed simulations. M.L.V.S.~and K.A.~derived analytical theory. F.G., M.L.V.S.~and K.A.~wrote the manuscript.

\section*{Competing interests}
The authors declare no competing interests.

\begin{acknowledgments}
We are indebted and grateful to Agnese Codutti. We further thank Jean-Daniel Julien for the hexagon generation code, Komal Bhattacharyya and Sylvie Lorthois for discussions, and David Kleinfeld and collaborators for sharing their data on the mouse brain microvasculature with us. This work was funded by the Max Planck Society, the European Research Council (ERC) under the European Union's Horizon 2020 research and innovation program (grant agreement No.~947630, FlowMem) (K.A.) and by the Federal Ministry of Education and Research (BMBF) and the Free State of Bavaria under the Excellence Strategy of the Federal Government and the L\"ander for the TUM Innovation Network ``Robot Intelligence in the Synthesis of Life'' (K.A.). This research was supported in part by grant NSF PHY-2309135 to the Kavli Institute for Theoretical Physics (KITP) and the Gordon and Betty Moore Foundation Grant No.~2019.02.
\end{acknowledgments}

%

\clearpage
\onecolumngrid

\setcounter{equation}{0}
\setcounter{figure}{0}
\setcounter{table}{0}
\renewcommand{\theequation}{S\arabic{equation}}
\renewcommand{\thefigure}{S\arabic{figure}}
\renewcommand{\thetable}{S\arabic{table}}
\renewcommand{\theHequation}{S\arabic{equation}}
\renewcommand{\theHfigure}{S\arabic{figure}}
\renewcommand{\theHtable}{S\arabic{table}}

\begin{center}
{\large\bfseries SI Appendix}\\[6pt]
{\bfseries Structural elements invoking resilience of brain microvasculature to pressure fluctuations}\\[4pt]
Florian Goirand, Mathieu Le Verge-Serandour, and Karen Alim
\end{center}
\vspace{1em}

\section*{Determining flow in mixed boundary condition flow networks}
The flow network composed of $N$ nodes is specified by its conductance-weighted graph Laplacian $ \mathscr{L}$
\begin{equation}
 \mathscr{L}_{ij}=-C_{ij}+\left(\sum_k C_{ik}\right)\delta_{ij}
\end{equation}
where $C_{ij}$ is the conductance of the vessel connecting the nodes $i,j$. The system is characterized by the pressure  $\vec{P}=\left(P_1,...,P_N\right)$ and the inflow at the nodes $\vec{I}=\left(I_1,...,I_N\right)$.
Pressures and inflow into the flow network are related by Kirchhoff's law, stating conservation of fluid volume at every network node, which in matrix representation reads,
\begin{equation}
\mathscr{L} \vec{P}=\vec{I}.
\label{eqn_Kirchhoff}
\end{equation}
We here solve for the flow rate in each individual vessel for the case of mixed boundary conditions, where for some nodes, pressure $P$ is specified, while for the remaining nodes, the inflow $I$ is given. Specifically, we specify the pressure at inlets and set outlets to a common pressure, which we chose to be zero by rescaling pressures.  All remaining network nodes are defined by a zero inflow rate. We order node indices such that the first $\mathcal{I}$ indices refer to nodes of zero inflow and the remaining $
\mathcal{P}$ nodes, refer to nodes with specified pressure, ordered from highest to lowest pressure, i.e.~inlets first, followed by outlets. With this notation, Kirchhoff's law \eqref{eqn_Kirchhoff} is written as
\begin{equation}
    \begin{bmatrix} \mathscr{L}_{\mathcal{I},\mathcal{I}} & \mathscr{L}_{\mathcal{I},\mathcal{P}} \\
\mathscr{L}_{\mathcal{P},\mathcal{I}} & \mathscr{L}_{\mathcal{P},\mathcal{P}}
\end{bmatrix} \cdot \begin{bmatrix} \vec{P}_{\mathcal{I}}\\\vec{P}_{\mathcal{P}} \end{bmatrix}=
\begin{bmatrix} \vec{I}_{\mathcal{I}}\\\vec{I}_{\mathcal{P}} \end{bmatrix}.
\end{equation}
Since the system is over-determined, we delete the last column and last row in $\mathscr{L}$, and the last entry in $\vec{P}$ and $\vec{I}$, which corresponds to one of the outlets at pressure zero. Keeping this change in numbering in mind, we retain the notation for convenience when equating the product to
\begin{equation}
\begin{bmatrix} \mathscr{L}_{\mathcal{I},\mathcal{I}} \vec{P}_{\mathcal{I}}+ \mathscr{L}_{\mathcal{I},\mathcal{P}} \vec{P}_{\mathcal{P}}\\
\mathscr{L}_{\mathcal{P},\mathcal{I}} \vec{P}_{\mathcal{I}}+\mathscr{L}_{\mathcal{P},\mathcal{P}} \vec{P}_{\mathcal{P}}
\end{bmatrix} =
\begin{bmatrix} \vec{I}_{\mathcal{I}}\\\vec{I}_{\mathcal{P}} \end{bmatrix}
\end{equation}
Here, $\vec{P}_{\mathcal{P}}$ and $\vec{I}_{\mathcal{I}}$ are specified, in addition to the weighted graph Laplacian $\mathscr{L}$. The remaining pressures $\vec{P}_{\mathcal{I}}$ in the system therefore follow from
\begin{equation}
\mathscr{L}_{\mathcal{I},\mathcal{I}} \vec{P}_{\mathcal{I}}+ \mathscr{L}_{\mathcal{I},\mathcal{P}} \vec{P}_{\mathcal{P}}=\vec{I}_{\mathcal{I}}=0,
\end{equation}
where we used that due to Kirchhoff's law the inflow at the nodes which are not inlets nor outlets is zero. Thus, the missing node pressures are given by
\begin{equation}
\vec{P}_{\mathcal{I}}= - \mathscr{L}_{\mathcal{I},\mathcal{I}}^{-1} \mathscr{L}_{\mathcal{I},\mathcal{P}} \vec{P}_{\mathcal{P}}.
\end{equation}
With the ordered pressure vector defined as $\vec{P}=(\vec{P}_{\mathcal{I}},\bar{P}_{\mathcal{P}})$, all pressures are determined and the flow in each tube connecting nodes $i,j$ follows from
\begin{equation}
Q_{ij}=\mathscr{L}_{ij}\left(P_i-P_j\right).
\end{equation}
keeping in mind that a tube is defined for $\mathscr{L}_{ij}\neq0$.

\section*{Pressure fluctuations induced by artery occlusion in the pial network}
To derive the magnitude of pressure fluctuations $\Delta_P$ accessible due to the occlusion of an artery in the pial network, we consider two adjacent nodes in the pial network where penetrating arterioles permeate into the cortex. We consider an occlusion of the artery between these two nodes and as such we abbreviate the node upstream of the occlusion $r$, for the $\rm reference$ node remaining at physiological pressure, and the node downstream of the occlusion $i$, for the reduced pressure potentially driving the flow in the penetrating artery to $\rm invert$. We set the outlet pressure to zero, such that the pressure fluctuation can be cast as
\begin{equation}
\frac{1}{\Delta_P} = \frac{P_i}{P_r}= 1-\frac{P_r-P_i}{P_r}.
\end{equation}
Rearranging the expression for the pressure fluctuation we find that both the pressure drop between reference and inverted node, $P_r-P_i$, as well as the pressure at the reference node, $P_r$, govern the pressure fluctuations. We therefore turn first to derive how the pressure drop $P_r-P_i$ changes $\delta P_{ri}$, due to the occlusion of the connecting tube. Note, considering the inverse of the pressure fluctuations here is crucial to keep the reference node as reference.

We derive the impact of a general change in the conductance of vessel $ri$, $C_{ri}=C_{ri,0} + \delta C_{ri}$ changes the graph Laplacian. We define the altered graph Laplacian $\mathscr{L}$ as:
\begin{equation}
\mathscr{L} = \mathscr{L}_0 + \delta C_{ri}\, \vec b_{ri} \otimes \vec b_{ri}^T
\quad\Rightarrow\quad
\boxed{\delta \mathscr{L} \equiv \mathscr{L} - \mathscr{L}_0 = \delta C_{ri}\, \vec b_{ri} \otimes \vec b_{ri}^T}
\label{eq:dL}
\end{equation}
where $\delta \mathscr{L}$ is the difference between the original Laplacian $\mathscr{L}_0$ and altered Laplacian and $\vec b_{ri} =\vec{e}_r-\vec{e}_i$ selecting the altered vessel by the basis vectors of its nodes $\vec{e}_r, \vec{e}_i$. $\delta \mathscr{L}$ is a mostly empty matrix, with non-zero entries only at the positions of nodes $r$ and $i$. Note that the vessel perturbation $\delta C_{ri}$ can in general be positive, corresponding to a expansion in diameter, or negative, corresponding to a constriction, but at minimum equals to $-C_{ri,0}$, in which case the vessel vanishes:
\begin{equation*}
\delta C_{ri} \in \left[-C_{ri,0}, +\infty\right[.
\end{equation*}

We determine the altered graph Laplacian by recalling the expression of Sherman--Morrison for an invertible matrix $A$:
\begin{equation}
(A + c\,\vec u \otimes \vec v^T)^{-1} = A^{-1} - \frac{c\,A^{-1}\vec u\,\vec v^T A^{-1}}{1 + c\,\vec v^T A^{-1}\vec u}.
\end{equation}
The Laplacian $\mathscr{L}$ is not invertible, since it has a zero eigenvalue associated to the eigenvector $\vec{1}$. For a connected graph, all other eigenvectors are orthogonal to $\vec{1}$, and the Laplacian is invertible on this orthogonal subspace. This is equivalent to use the Moore-Penrose pseudo-inverse Laplacian $\mathscr{L}^\dagger$ in the Sherman-Morrison formula, which is true as long as the graph stays connected: a disconnection would generate an additional zero eigenvalue. Thus, using $A = \mathscr{L}$, $c = \delta C_{ri}$, $\vec u = \vec v = \vec b_{ri}$ we obtain
\begin{align*}
\left(\mathscr{L}_0 + \delta C_{ri}\,\vec b_{ri}\vec b_{ri}^T\right)^{\dagger}
&= \mathscr{L}_0^\dagger - \delta C_{ri}\,\frac{\mathscr{L}_0^\dagger \vec b_{ri}\vec b_{ri}^T \mathscr{L}_0^\dagger}{1 + \delta C_{ri}\,\underbrace{\vec b_{ri}^T \mathscr{L}_0^\dagger \vec b_{ri}}_{R_{\rm eff,0}(r,i)}} \\
\Leftrightarrow\quad (\mathscr{L})^\dagger
&= \mathscr{L}_0^\dagger - \frac{\delta C_{ri}}{1+\delta C_{ri} R_{\rm eff,0}(r,i)}\, \mathscr{L}_0^\dagger \vec b_{ri}\vec b_{ri}^T \mathscr{L}_0^\dagger,
\end{align*}
with $R_{\rm eff,0}(r,i)$ the effective resistance, a well-known measure in graph theory \cite{Spielman.2011}, which is defined by the pressure difference between node $r$ and $i$ which generates a flow of magnitude one, $P_r-P_i=R_{\rm eff}(r,i)$  or equivalently $R_{\rm eff}(r,i) =\vec{b}_{ri}^T\mathscr{L}^\dagger\vec{b}_{ri}$. We, thus, find the change of  pseudo-inverse Laplacian:
\begin{equation}
    \delta \mathscr{L}^\dagger = \mathscr{L}^\dagger - \mathscr{L}_0^\dagger = -\frac{\delta C_{ri}}{1+\delta C_{ri} R_{\rm eff,0}(r,i)}\, \mathscr{L}_0^\dagger \vec b_{ri}\vec b_{ri}^T \mathscr{L}_0^\dagger.
    \label{eq:dLdag}
\end{equation}

\begin{figure}[h]
    \centering
    \includegraphics[width=0.5\linewidth]{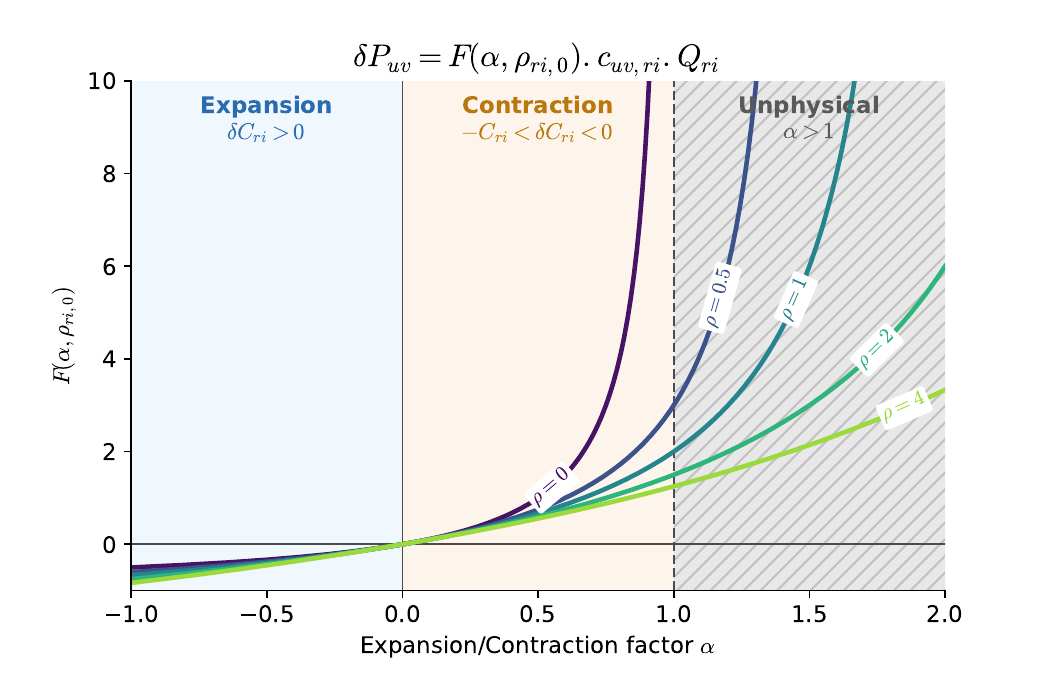}
    \caption{Amplification $F$ vs.~relative change in vessel conductance $\alpha$ at several relative resistances $\rho$. Negative $\alpha$ corresponds to tube expansion, while positive $\alpha$ corresponds to contractions, limited by $\alpha=1$.}
    \label{fig:F_alpha}
\end{figure}

From the change in pseudo-inverse Laplacian, we derive the change in pressured drop between two arbitrary nodes $u$ and $v$ by selecting them with the $\vec{b}_{uv}$
\begin{align*}
\delta P_{uv}
&= \vec b_{uv}^T\cdot(\vec p\, - \vec p_0)
= \vec b_{uv}^T\left[\mathscr{L}^\dagger \vec{I}_0 - \mathscr{L}_0^\dagger \vec{I}_0\right]
= \vec b_{uv}^T\, \delta \mathscr{L}^\dagger\, \vec{I}_0 \\
&\overset{\eqref{eq:dLdag}}{=} \vec b_{uv}^T\left[-\frac{\delta C_{ri}}{1+\delta C_{ri}R_{\rm eff,0}(r,i)}\right] \mathscr{L}_0^\dagger \vec b_{ri}\vec b_{ri}^T \mathscr{L}_0^\dagger \vec{I}_0.
\end{align*}
Thus, we find that the pressure drop between node $u$ and $v$ is related to a change in conductance at the vessel connecting nodes $r$ and $i$ by
\begin{equation}
\delta P_{uv} = -\frac{\delta C_{ri}}{1+\delta C_{ri}R_{\rm eff,0}(r,i)}\left(\vec b_{uv}^T \mathscr{L}_0^\dagger \vec b_{ri}\right)\left(\vec b_{ri}^T \mathscr{L}_0^\dagger \vec{I}_0\right).
\label{eq:dp}
\end{equation}
To interpret this general result in our context we now turn to rearrange the terms on the right hand side. First of all, we rewrite the changed conductance as $C_{ri} \rightarrow (1-\alpha)C_{ri,0}$, where $\delta C_{ri} = -\alpha C_{ri,0}$, such that the coefficient $\alpha \in \, ]-\infty, 1]$ now discriminates three different cases. 1) $\alpha<0$ corresponds to $\delta C_{ri} > 0$ where the vessel diameter increases, and its resistance decreases. 2) $0 < \alpha < 1$ corresponds to $-C_{ri,0} < \delta C_{ri} < 0$ where the vessel diameter decreases, and vessel resistance increases. And last our prime interest the occlusion 3) $\alpha = 1$ corresponding to $\delta C_{ri} = -C_{ri,0}$ where the vessel is diameter is zero effectively describing a full occlusion. Second, we identify $\vec b_{uv}^T \mathscr{L}_0^\dagger \vec b_{ri}=c_{uv,ri}$ as the vessel-vessel coupling function, which can be interpreted as a discrete second derivative of the network Green's function, and decays as a power law $c_{uv,ri}\sim d_{uv,ri}^{-2}$ of the distance $d_{uv,ri}$ between edges \cite{Strake.2019,Verge-Serandour.2026}. The further the edges $(u,v)$ and $(r,i)$, the lesser the vessel-vessel coupling function. Third, we recall Ohm's law for the vessel $ri$ before alteration $C_{ri,0}\vec b_{ri}^T (\mathscr{L}_0^\dagger \vec{I}_0)= C_{ri,0}\vec b_{ri}^T \vec{P}_0 =C_{ri,0}(P_{r,0}-P_{i,0})=Q_{ri,0}$. Last we express the effective resistance in terms of the easier to interpret relative resistance $\rho_{ri} = R_{ri}/R_{ri, \rm net}$, which denotes the resistance of a vessel $ri$ relative to the resistance of routing a flow inserted at node $r$ and withdrawn at node $i$ through the remaining network without vessel $ri$ \cite{Marbach.2023,Verge-Serandour.2026},  $R_{\rm eff,0}(r,i) = \frac{R_{ri,0}}{1+\rho_{ri,0}}$ such that the change in pressure is
\begin{equation}
\delta P_{uv} = \frac{\alpha\, C_{ri,0}(1+\rho_{ri,0})}{1+\rho_{ri,0}-\alpha}\, c_{uv,ri}\,(P_r - P_i) = F(\alpha, \rho_{ri,0})\; c_{uv,ri}\,Q_{ri,0}
\label{eq:dp_F}
\end{equation}
where $F(\alpha,\rho_{ri,0}) = \dfrac{\alpha(1+\rho_{ri,0})}{1+\rho_{ri,0}-\alpha}$ denotes an amplifying function. The magnitude of the amplifying function depends on both the relative resistance of $ri$ before alteration and the alteration $\alpha$. The relative resistance $\rho_{ri,0}$ measures how much flow between node $r$ and $i$ is routed through alternative routes in the rest of the network, relative to the flow is routed directly through $r$ and $i$. If no alternative route exists, $\rho_{ri,0}=0$ and $ri$ acts as a bridge. Occluding the vessel $ri$ would disconnect the network, $F$ then becomes singular, causing the pressure drop to go to infinity. For any $\rho_{ri,0}>0$, i.e., vessels that are not bridges, occlusion does not cause a divergence, since $1+\rho-\alpha >0$, yet the amplifying function may still be very large. The amplifying function is only small for large $\rho_{ri,0}$, i.e., when a large fraction of the flow between node $r$ and $i$ is anyway rooted through the rest of the network already, and the vessel is superfluous. As a function of $\alpha$ the amplifying function initially grows linearly with $\alpha$ for $\alpha \sim 0$, but the impact of $\rho_{ri,0}$ becomes significant as $\alpha>0.5$ and the vessel contracts significantly, see Fig.~\ref{fig:F_alpha}.

We can now evaluate the analytical result \eqref{eq:dp_F} for the change in pressure drop $\delta P_{uv}$ at the occluding vessel to estimate the pressure fluctuations caused by the occlusion.
\begin{equation}
\frac{1}{\Delta_P}=1-\frac{P_{r,0}-P_{i,0}+\delta P_{ri}}{P_r}=1-\frac{P_{r,0}-P_{i,0}+F(\alpha,\rho_{ri,0})c_{ri,ri}Q_{ri,0}}{P_r}=1-\frac{P_{r,0}-P_{i,0}}{P_r}\left(1+\frac{F(\alpha,\rho_{ri,0})}{1+\rho_{ri,0}}\right),
\end{equation}
where we used that the vessel-vessel coupling function $c_{ri,ri}=R_{\rm{eff}}(r,i)=\frac{R_{ri}}{1+\rho_{ri,0}}$ is the effective resistance of the tube prior to occlusion, such that $c_{ri,ri}Q_{ri}=\frac{P_{r,0}-P_{i,0}}{1+\rho_{ri,0}}$. Therefore, the magnitude of pressure fluctuations is governed by the amplifying function $F(\alpha, \rho_{ri,0})/(1+\rho_{ri,0}) = \alpha / (1+\rho_{ri,0}-\alpha)$. For full occlusion $\alpha=1$, hence $\frac{1}{\Delta_P} = 1-\frac{P_{r,0}-P_{i,0}}{P_r}\left(1+\frac{1}{\rho_{ri,0}}\right)$. The relative resistance, $\rho_{ri}=R_{ri}/{R_{ri,\rm{net}}}$, can be estimated by assuming that the resistance $R_{ri,\rm{net}}$ for routing flow through the pial network is governed by the shortest loop between nodes $r$ and $i$ alternate to their direct connection that is occluded. For simplicity assuming that all arteries have same diameters the resistance only differ in the length of the occluding tube and the alternate loop, i.e., $\rho_{ri}\approx l_{ri}/l_{ri, \rm{net}}$, and that the upstream pressure $P_r=P_{r,0}$ remains unaffected by the occlusion, since multiple alternative routes exists, such that the pressure fluctuations are
\begin{equation}
\frac{1}{\Delta_P}\approx1-\frac{P_{r,0}-P_{i,0}}{P_{r,0}}\left(\frac{l_{ri,\rm{net}}}{l_{ri}}+1\right).
\end{equation}
We readily see that pressure fluctuations can become very large if the second term approaches $1$. We therefore estimate both terms order of magnitude.

Since the inter-node distance $l_{ri}$ can be as small as one hundredth or less than the route along the alternate loop $l_{ri,\rm{net}}$ \cite{Blinder.2010} pressure fluctuations can easily augment to a hundredfold solely based on the occlusion dynamics alone.
\begin{equation}
\left(\frac{l_{ri,\rm{net}}}{l_{ri}}+1\right)\approx \mathcal{O}(10^2).
\end{equation}
We further estimate the relative pressure drop contribution as
\begin{equation}
    \frac{P_{r,0}-P_{i,0}}{P_{r,0}}= \frac{8\mu l_{r,i}U_{ri,0}}{\pi r_{ri}^2P_{r,0}} \approx \mathcal{O}(10^{-2}),
\end{equation}
with a pial artery flow velocity of $U_{ri,0}=10$mm/s \cite{Glueck.2024}, a  pial artery pressure of $P_{r,0}=40$mmHg \cite{Baumbach.2003}, an internode length of $l_{ri}=0.1$mm \cite{Blinder.2010}, a  pial artery radius of $r_{ri}=0.01$mm \cite{Glueck.2024}, and calculating the apparent blood viscosity for such parameters to $\mu=2.625\times 10^{-5}$mmHg s \cite{Blinder.2013}.

Taken together we find that the dimensions and loopy structure of the pial network provide the potential for large pressure fluctuations as
\begin{equation}
\Delta_P=\frac{1}{1-\mathcal{O}(10^{-2})\mathcal{O}(10^2)}.
\end{equation}
Therefore the large loops of the pial network architecture combined with the often very short distance of less than 0.1mm between the inlets of penetrating arterioles cause large pressure fluctuations in the event of a vessel occlusion.
For example assuming parameters as stated above and $l_{ri,\rm{net}}=5$mm and  we reach $\Delta_P= 6$, but also easily at $l_{ri,\rm{net}}=5.9$mm $\Delta_P=71$.

\section*{Comparison between hierarchy factor and \texorpdfstring{$\mathcal{C}$}{C}}
In the two-dimensional microvasculature model, we measure hierarchy in two qualitatively equivalent ways.
First, we compare the conductance of the shortest conductance-weighted path through the capillary bed connecting the two main arterioles each at the fourth vessel segment down their inlets  $C_{\rm capillary}$ to the conductance of the arterioles $C_{\rm arteriole}$ with $\mathcal{C}^{\rm 2D}:=C_{\rm capillary}/C_{\rm arteriole}$ to measure hierarchy. The measure $\mathcal{C}^{\rm 2D}$ is independent of a two-dimensional embedding of the network and therefore a universal choice.

Second, since we construct hierarchy in our two-dimensional microvasculature model by increasing the radius of arteriole vessels, $r_{j, \rm arteriole}$, by the hierarchy factor $h$ compared to the radius of the capillaries in the network, i.e.~$r_{j, \rm arteriole}=h r_{j, \rm capillary}$, the hierarchy factor $h$ also well approximates the ratio of average arteriole radius to capillary radius $h\approx\langle r_{\rm arteriole}\rangle/\langle r_{\rm capillary}\rangle$ and thus the hierarchy of the network.

Both measures of hierarchy are related since vessel conductance scales with vessel radius as $C \propto r^4$. Thus, the fourth power of the hierarchy factor is related to the ratio of average arteriole to capillary conductance $h^4=\langle C_{\rm arteriole}\rangle/\langle C_{\rm capillary}\rangle$. Now, this fourth power of the hierarchy factor is not exactly the same as $\mathcal{C}$, since $\mathcal{C}$  compares the total conductance along a path through the capillary bed, with $C_{\rm path}=\left( \sum_{i} \frac{1}{C_{i,\rm capillary}}\right)^{-1}$ to the total conductance of the arteriole, with $C_{\rm arteriole}=\left( \sum_{j} \frac{1}{C_{j,\rm arteriole}}\right)^{-1}$. As such, the number of vessels summed along the path and the arteriole creates a factorial difference which underestimates hierarchy by the $\mathcal{C}^{\rm 2D}$ measure compared to the hierarchy factor. Given that the average conductance of the capillary path is considered, $\mathcal{C}^{\rm 2D}$ also fluctuates more, which is why we prefer the hierarchy factor $h$ as a direct measure of hierarchy in our two-dimensional microvasculature model.

\section*{Analytical derivation of inversion condition in H structure}
To analytically derive the inversion condition within an H structure, we consider a reference pressure $P_{\mathrm{reference}}>0$ at one inlet and an inversion pressure $P_{\mathrm{invert}}>0$ at the other inlet, as well as zero pressure at both opposing outlets and address at which inversion pressure $P_{\mathrm{invert}}$ the flow in the vein downstream from the node changes direction, i.e.~gets inverted,  see Fig.~\ref{fig:3}A. We assign a conductance $C_A$ to both penetrating arterioles, which are cross-connected at a distance $x$ above the outlets by a lateral vessel representing the capillary bed of conductance $C_L$. As conductance scales inversely with distance, each arteriole section connecting an inlet to the lateral vessel has conductance $C_A/(1-x)$, while the remaining arteriole section connecting to the outlet has a conductance of $C_A/x$. To generalize our results to penetrating arterioles of different conductance, we reassign the penetrating arteriole at reference pressure at the inlet a conductance of $aC_A$ instead of the $C_A$ as its parallel penetrating arteriole.

Thus, if we order the nodes of the H structure by column inlet to lateral vessel with the outlet last, the conductance-weighted graph Laplacian of the H structure reads
\begin{equation}
\begin{bmatrix}
 \frac{C_A}{1-x}&- \frac{C_A}{1-x}&0&0&0&0\\
 -\frac{C_A}{1-x}& \frac{C_A}{1-x} + C_L + \frac{C_A}{x}&0&- C_L&-\frac{C_A}{x}&0\\
0&0&  \frac{aC_A}{1-x} &- \frac{aC_A}{1-x}&0&0\\
 0&- C_L&- \frac{aC_A}{1-x}& \frac{aC_A}{1-x} + C_L + \frac{aC_A}{x}&0&-\frac{aC_A}{x}\\
0&-\frac{C_A}{x}&0&0&\frac{C_A}{x}&0\\
0&0&0&-\frac{aC_A}{x}&0&\frac{aC_A}{x}
\end{bmatrix}.
\end{equation}
Since the pressures at outlet nodes are set to zero, we can reduce the matrix by neglecting the zero pressure rows and columns, obtaining the following pressure flow relationship
\begin{equation}
\begin{bmatrix}
    I_{\rm invert}\\ 0\\ I_{\rm reference}\\ 0
\end{bmatrix}=
\begin{bmatrix}
 \frac{C_A}{1-x}&- \frac{C_A}{1-x}&0&0\\
 -\frac{C_A}{1-x}& \frac{C_A}{1-x} + C_L + \frac{C_A}{x}&0&- C_L\\
0&0&  \frac{aC_A}{1-x} &- \frac{aC_A}{1-x}\\
 0&- C_L&- \frac{aC_A}{1-x}& \frac{aC_A}{1-x} + C_L + \frac{aC_A}{x}\\
\end{bmatrix}\cdot
\begin{bmatrix}
    P_{\rm invert}\\ P_{\rm{Ll}}\\P_{\rm reference}\\P_{\rm{Lr}}
\end{bmatrix}.
\end{equation}
Note, that network nodes at the lateral vessel have no additional inflow and therefore constrain the pressures at the lateral vessel nodes $P_{Ll}$ and $P_{Lr}$, such that in turn we determine the flow along the inverting penetrating arteriole to be
\begin{equation}
Q_{\rm invert}=I_{\rm invert}= \frac{C_A \left(a C_A P_{\rm invert}-C_L x^2 (a P_{\rm reference}+P_{\rm invert})+(a+1) C_L P_{\rm invert} x\right)}{a C_A-\left((a+1) C_L x^2\right)+(a+1) C_L x}.
\end{equation}
The unperturbed flow directs from inlets at the surface toward the capillary bed. Therefore inversion happens when $I_{\rm invert}<0$. Since all conductances are positive and $x<1$ by definition, inversion is governed by the numerator of the flow only.
Defining non-dimensional parameters for the conductance ratio of capillary bed to penetrating arterioles $\mathcal{C}^{\rm H}:=C_L/C_A$ and the ratio of reference to inversion pressure, denoting the pressure fluctuations, $\Delta_P^{\rm H}:=P_{\rm reference}/P_{\rm invert}$ the inversion condition reads
\begin{equation}
a + (1 + a) \mathcal{C}^{\rm H} x - \mathcal{C}^{\rm H} (1 + a \Delta_P^{\rm H}) x^2<0,
\end{equation}
which can be rearranged to state the inversion condition as constraint on the pressure fluctuations
\begin{equation}
\Delta_P^{\rm H}>\frac{1}{\mathcal{C}^{\rm H} x^2}+\frac{1}{x}+\frac{1}{a}\left(\frac{1}{x}-1\right),
\end{equation}
which in the case of two arterioles of the same strength, i.e.~$a=1$ reduces to
\begin{equation}
\Delta_P^{\rm H}>\frac{1}{\mathcal{C}^{\rm H} x^2}+\frac{2}{x}-1,
\end{equation}
in agreement with simulation data from the two-dimensional and three dimensional model.

\begin{figure}[h]
    \centering
    \includegraphics[width=0.5\linewidth]{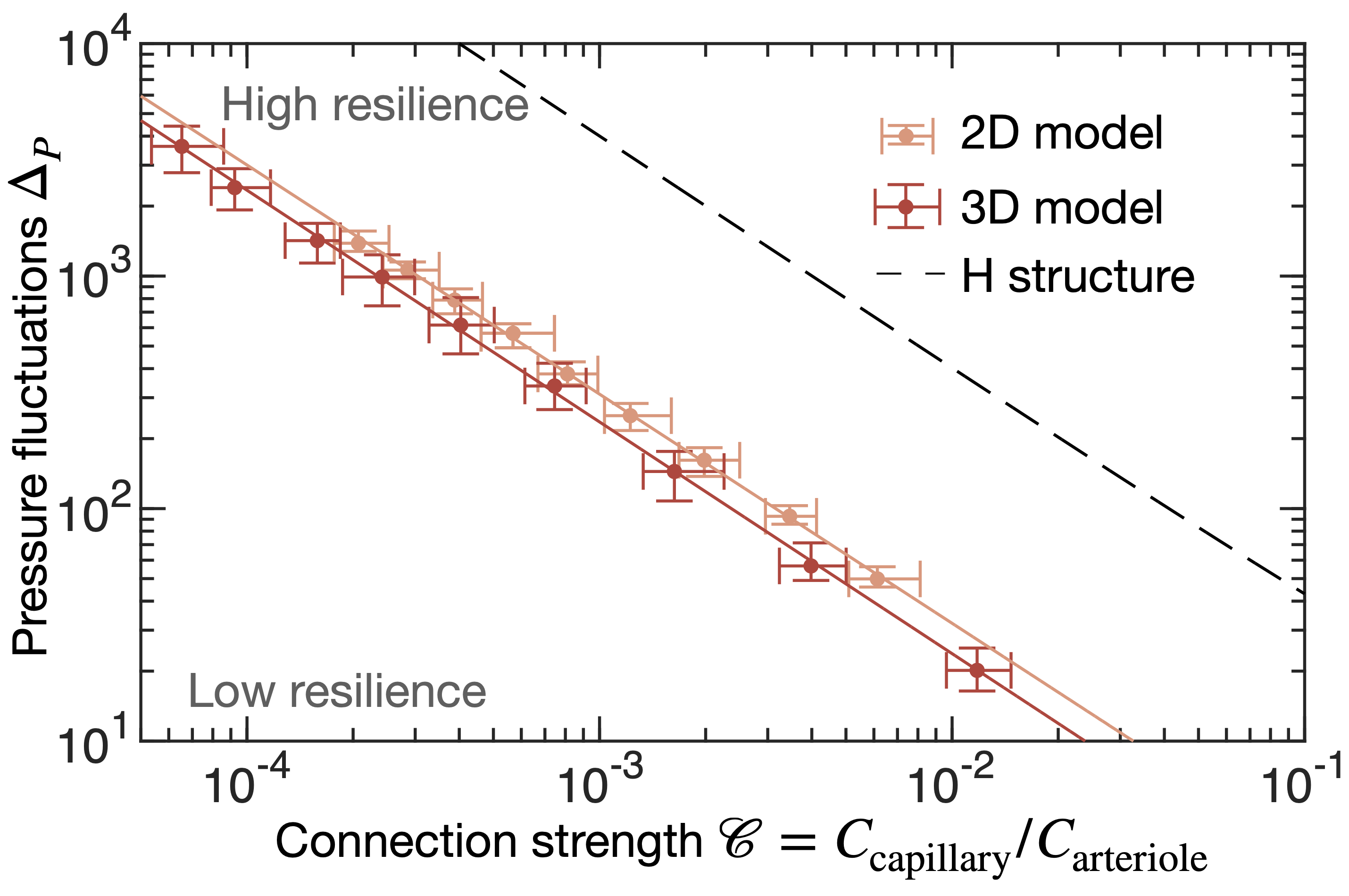}
    \caption{In the limit of small connection strength $\mathcal{C}\in[10^{-2},10^{-4}]$ both two-dimensional and three-dimensional model data follow the $\mathcal{C}^{-1}$ dependence predicted by H structure, with fit exponents of -0.9855 and -0.9966, respectively.}
    \label{fig:smallC}
\end{figure}

\subsection*{Derivation of inversion condition in H structure with collaterals}
The analytical derivation of the inversion condition within an H structure with collaterals follows the previous derivation of the H structure in approach just expanded in network geometry. As illustrated in Fig.~\ref{fig:3}B, we now consider additional surface arterioles of conductance $C_{SA}$ upstream of the penetrating arterioles forming an H structure. The surface arterioles are interconnected by an additional surface collateral of conductance $C_S$ at the inlets of the previously considered penetrating arterioles of the H structure of conductance $C_A$. We are interested to derive the condition for inversion of flow in the penetrating arteriole upon pressure fluctuations at the inlets of the surface arterioles, $P_{\rm invert}^{\rm surf}$ and $P_{\rm reference}^{\rm surf}$. For simplicity we now consider both penetrating arterioles and surface arterioles to be of same conductance, i.e.~$a=1$ and assume $x=0.5$.  This geometry is represented by the following conductance-weighted graph Laplacian:
\begin{equation}
\begin{bmatrix}
C_{SA}& 0&-C_{SA}&0&0& 0&0&0\\
0& C_{SA}& 0& 0& -C_{SA}& 0&0&0\\
-C_{SA}& 0&C_{SA} + C_S + 2C_A&- 2C_A&- C_S&0&0&0\\
0& 0& -2C_A& 2C_A + C_L + 2C_A&0&- C_L&-2C_A&0\\
 0&-C_{SA}&-C_S&0&C_{SA} + 2C_A + C_S&- 2C_A&0&0\\
0& 0& 0&- C_L&- 2C_A& 2C_A + C_L + 2C_A&0&-2C_A\\
0& 0&0&-2C_A&0&0&2C_A&0\\
0& 0&0&0&0&-2C_A&0&2C_A
\end{bmatrix}.
\end{equation}
Since the pressures at outlet nodes are set to zero, we can reduce the matrix by neglecting the zero pressure rows and columns,
obtaining the following pressure flow relationship
\begin{equation}
\begin{bmatrix}
    I^{\rm surf}_{\rm invert}\\ I^{\rm surf}_{\rm reference}\\0\\0\\0\\ 0
\end{bmatrix}=
\begin{bmatrix}
C_{SA}& 0&-C_{SA}&0&0& 0\\
0& C_{SA}& 0& 0& -C_{SA}& 0\\
-C_{SA}& 0&C_{SA} + C_S + 2C_A&- 2C_A&- C_S&0\\
0& 0& -2C_A& 4C_A + C_L&0&- C_L\\
 0&-C_{SA}&-C_S&0&C_{SA} + 2C_A + C_S&- 2C_A\\
0& 0& 0&- C_L&- 2C_A& 4C_A + C_L
\end{bmatrix}\cdot
\begin{bmatrix}
    P^{\rm surf}_{\rm invert}\\P^{\rm surf}_{\rm reference}\\P_{Sl}\\P_{Ll}\\P_{Sr}\\P_{Lr}
\end{bmatrix}.
\end{equation}
With the extension by surface arterioles and collateral we are now interested in the change in sign of the flow $Q^{\rm surf}_{\rm invert}=2C_A(P_{Sl}-P_{Ll})$. Inverting the reduced conductance-weighted graph Laplacian all node pressures are expressed in terms of the inflows at the surface arterioles $I^{\rm surf}_{\rm invert}$ and $I^{\rm surf}_{\rm reference}$, but since the inlet pressures at the surface arterioles, $P^{\rm surf}_{\rm invert}$ and $P^{\rm surf}_{\rm reference}$, are known we can use their expressions to determine the inflows at the surface arterioles, which, once inserted into the expressions for the pressures $P_{Sl}$, $P_{Ll}$, $P_{Sr}$, and $P_{Lr}$, determine them as a function of the inlet pressures. To obtain non-dimensional parameters we normalize pressures by $P^{\rm surf}_{\rm invert}$ and conductances by arteriole conductance $C_A$, such that the inversion condition depends on $\Delta_P^{\rm surf}=P^{\rm surf}_{\rm reference}/P^{\rm surf}_{\rm invert}$, $\mathcal{C}^{\rm H}=C_L/C_A$, $\tilde{C}_S=C_S/C_A$, $\tilde{C}_{SA}=C_{SA}/C_A$.

With the pressures at hand we first calculate the pressure fluctuations at the inlets of the penetrating arterioles relative to the pressure fluctuations at the surface arterioles to
\begin{equation}
\Delta_P^{\rm H} =
\frac{(2 \mathcal{C}^{\rm H}+4) \Delta_P^{\rm surf} (\tilde{C}_S+\tilde{C}_{SA}+1)+\mathcal{C}^{\rm H} (2 \tilde{C}_S+\Delta_P^{\rm surf}+1)+4 \tilde{C}_S}{(2 \mathcal{C}^{\rm H}+4) (\tilde{C}_S \Delta_P^{\rm surf}+\tilde{C}_S+\tilde{C}_{SA}+1)+\mathcal{C}^{\rm H} (\Delta_P^{\rm surf}+1)}.
\label{eqn_presrel}
\end{equation}
It is particularly interesting to consider the limit of diverging pressure fluctuation at the surface arterioles, i.e.~$\Delta_P^{\rm surf}\to \infty$, which exemplifies that the pressure fluctuations at the penetrating arterioles are shielded by the collaterals, limiting pressure fluctuations at the inlets of penetrating arterioles with increasing collatoral conductance relative to surface arteriole conductance,
\begin{equation}
\lim_{\Delta_P^{\rm surf}\to \infty}\Delta_P^{\rm H}=\frac{2 (\mathcal{C}^{\rm H}+2)(\tilde{C}_S+\tilde{C}_{SA}+1)+\mathcal{C}^{\rm H}}{2 (\mathcal{C}^{\rm H}+2) \tilde{C}_S+\mathcal{C}^{\rm H}}.
\end{equation}

Subsequently, we determine the flow in the considered penetrating arteriole to
\begin{equation}
\frac{Q^{\rm surf}_{\rm invert}}{C_{A}P_{\rm reference}^{\rm surf}}
=\tilde{C}_{SA}\frac{\Delta_P^{\rm surf} \left(2\tilde{C}_S( \mathcal{C}^{\rm H}  +2)-\mathcal{C}^{\rm H} \tilde{C}_{SA}\right)+\mathcal{C}^{\rm H} \tilde{C}_{SA}+2\mathcal{C}^{\rm H}+2(\mathcal{C}^{\rm H} +2 ) (\tilde{C}_{SA}+\tilde{C}_{S}+1)}{4 (\tilde{C}_{SA}+1) ((\mathcal{C}^{\rm H}+2) (\tilde{C}_{SA}+2 \tilde{C}_{S}+1)+\mathcal{C}^{\rm H})}.
\end{equation}
We determine inversion once $Q^{\rm surf}_{\rm invert}<0$. Since the denominator in $Q^{\rm surf}_{\rm invert}$ is positive as all conductances are positive, the inversion condition is given by the numerator of $Q^{\rm surf}_{\rm invert}$, which entails
\begin{equation}
\Delta_P^{\rm surf} \left(-2\tilde{C}_{S}( \mathcal{C}^{\rm H}   +2)+\mathcal{C}^{\rm H} \tilde{C}_{SA}\right)>\mathcal{C}^{\rm H} \tilde{C}_{SA}+2\mathcal{C}^{\rm H}+2(\mathcal{C}^{\rm H} +2 ) (\tilde{C}_{SA}+\tilde{C}_{S}+1).
\end{equation}
Now the right-hand side of this inequality is always positive, yet $\Delta_P^{\rm surf}$, which is also positive by definition, is multiplied by a prefactor that can change sign. If the prefactor is negative, the inequality can never be fulfilled. We, therefore, determine that inversion is impossible for
\begin{equation}
    \frac{\mathcal{C}^{\rm H} }{\mathcal{C}^{\rm H}   +2} <2\frac{\tilde{C}_{S}}{\tilde{C}_{SA}}=2\frac{C_S}{C_{SA}}.
\end{equation}
So inversion for the case with collaterals requires
\begin{equation}
\Delta_P^{\rm surf} >\frac{\mathcal{C}^{\rm H} \tilde{C}_{SA}+2\mathcal{C}^{\rm H}+2(\mathcal{C}^{\rm H}  +2 ) (\tilde{C}_{SA}+\tilde{C}_{S}+1)}{\mathcal{C}^{\rm H} \tilde{C}_{SA}-2\tilde{C}_{S}( \mathcal{C}^{\rm H}   +2)}.
\end{equation}
We can also express the inequality condition in the following form
\begin{equation}
\Delta_P^{\rm surf} >\frac{\mathcal{C}^{\rm H} +2\mathcal{C}^{\rm H}/\tilde{C}_{SA}+2(\mathcal{C}^{\rm H}  +2 ) (1+{C}_{S}/{C}_{SA}+1/\tilde{C}_{SA})}{\mathcal{C}^{\rm H}-2{C}_{S}/C_{SA}( \mathcal{C}^{\rm H}   +2)}.
\end{equation}
Employing how pressure fluctuations at the inlets of surface arterioles relate to pressure fluctuation at the inlets of penetrating arterioles \eqref{eqn_presrel} we recover the previous H structure result for required pressure fluctuation, here for the considered case of $x=1/2$ and $a=1$
\begin{equation}
\Delta_P^{\rm H}>\frac{4}{\mathcal{C}^{\rm H}}+3.
\end{equation}

\end{document}